\documentclass{egpubl}
\preprint
\pdfSubject{Preprint}

\usepackage[T1]{fontenc}
\usepackage{dfadobe}

\usepackage{cite}
\BibtexOrBiblatex
\electronicVersion
\PrintedOrElectronic
\hypersetup{
  pdfkeywords={molecular visualization, solvent-excluded surface, image-space construction},
  hypertexnames=false
}
\ifpdf \usepackage[pdftex]{graphicx} \pdfminorversion=7 \pdfcompresslevel=9
\else \usepackage[dvips]{graphicx} \fi

\usepackage{egweblnk}
\usepackage{amsmath,amssymb}
\usepackage{algorithm}
\usepackage{algpseudocode}
\usepackage{booktabs}
\usepackage{tabularx}
\usepackage{microtype}

\title[ISSES: Real-Time Visualization of Solvent-Excluded Surfaces via Image-Space Construction]%
      {ISSES: Real-Time Visualization of Solvent-Excluded Surfaces via Image-Space Construction}

\author[D.\ Jia, M.\ Rasch, \& I.\ Viola]
{\parbox{0.98\textwidth}{\centering Donggang Jia$^{1}$, Martina Rasch$^{2}$, and Ivan Viola$^{1}$}
        \\
{\parbox{0.98\textwidth}{\centering
         $^1$Computer, Electrical and Mathematical Sciences and Engineering Division, KAUST, Saudi Arabia\\
         $^2$AIT Austrian Institute of Technology, Vienna, Austria}}}
\begin{document}

\teaser{
 \centering
 \includegraphics[width=0.98\linewidth]{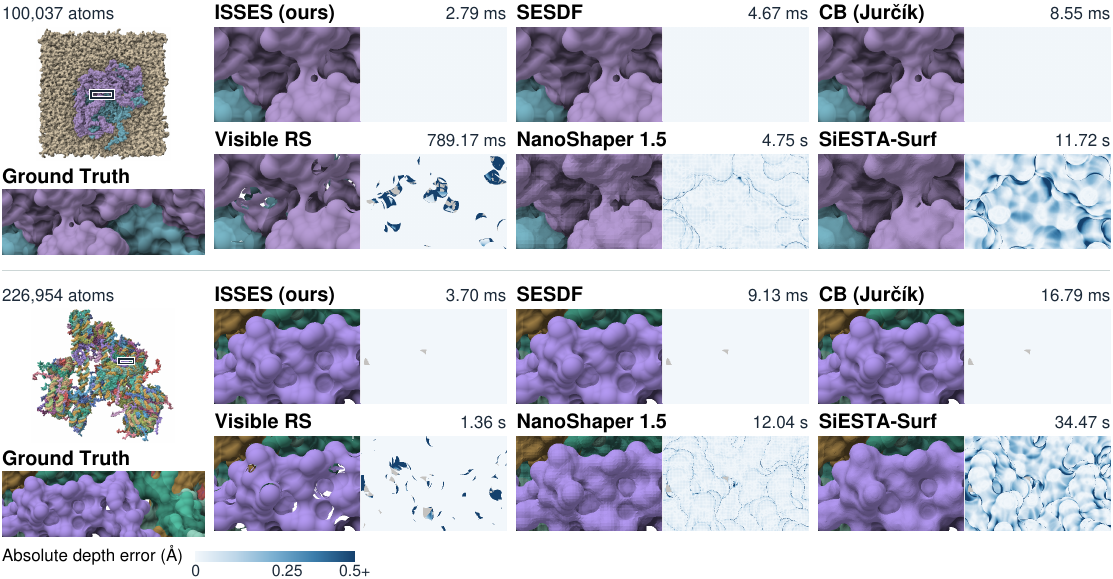}
 \caption{Six SES methods render Sec61 (top) and chromatin (bottom). The ground-truth image shows the boxed region with the same shading as the method panels. Each method panel shows the rendered surface on the left and per-pixel absolute first-hit depth error relative to ground truth on the right (gray where either has no hit). Times give median SES construction time per update.}
 \label{fig:teaser}
}

\maketitle
%-------------------------------------------------------------------------
\begin{abstract}
The solvent-excluded surface (SES) reveals how molecular pockets and channels change along a molecular dynamics trajectory. During playback, a full-molecule rebuild generates patches throughout the assembly at each coordinate update, even for a close-up of one pocket or channel. To reduce this cost, we present ISSES (Image-Space Solvent-Excluded Surface), which limits reconstruction to patches that could affect the current view. ISSES uses van der Waals depth to bound where each camera ray can first hit the SES and selects atoms whose support overlaps that segment. We prove that this selection retains all atoms that can form or clip visible patches, including occluded atoms. ISSES constructs analytical patches from the selected atoms' full three-dimensional neighborhoods and renders the nearest valid intersections. On representative views of three trajectories and two static structures, ISSES builds the SES $1.55$--$6.28\times$ as fast as the fastest baseline per dataset. Peak construction GPU memory stays low as hidden atoms are added in a fixed view. First-hit depths and coverage closely match the CPU reference. ISSES quickly visualizes changing pockets and channels in large assemblies.



\end{abstract}

%-------------------------------------------------------------------------
\section{Introduction}

A central task in molecular visualization is to understand how the motions of individual atoms reshape a molecule over time, from changes in its overall conformation to local rearrangements at its interface with the surrounding solvent~\cite{Krone09}. Along a molecular dynamics (MD) trajectory, a protein can expose a binding pocket, narrow a channel, or open a passage to the surrounding solvent. The solvent-excluded surface (SES) describes these features at the scale of a solvent molecule. It bounds the volume that a spherical probe cannot sweep as it rolls over the atoms' van der Waals (vdW) spheres~\cite{Connolly83}. The probe radius determines which gaps between atoms the probe can enter. A passage that appears open on the SES for a small probe can close when a larger probe is used.

Visualizing the SES along a trajectory helps researchers see where a passage opens and how it evolves~\cite{Jurcik16}. For example, tracking cavities in simulations of two lipases revealed when they connected buried active sites to the protein surface, suggesting possible routes for substrates~\cite{KroneCavities11}. To inspect an opening that lasts only a few frames, a researcher can zoom in on the channel entrance, pause on a frame where it is open, and rotate the view to inspect a constriction farther inside. During playback, this close-up can fill most of the image with a small part of the molecular surface.

For a single conformation, a common workflow constructs the SES of the entire molecule once and reuses it as the camera moves. To accelerate this construction, GPU contour buildup processes the contours of many atoms in parallel~\cite{Krone11}, while SESDF classifies the intersection circles of probe-expanded atoms to limit further intersection tests~\cite{Sesdf24}. Consider instead holding the camera on the Sec61 channel in Figure~\ref{fig:teaser} while the trajectory advances. The channel walls change from frame to frame, so their surface must follow the new coordinates. A full rebuild searches for neighboring atoms and constructs patches throughout the 100,037-atom membrane system, including patches buried behind the channel wall. If the user only wants to inspect the SES from the current viewpoint, the renderer can draw the frame as soon as the required patches are available, before the full SES has been constructed.

In the rendered image, each pixel that shows the channel takes its surface depth and normal from the first SES patch its viewing ray meets. Patches farther along that ray are hidden at that pixel, and a patch hidden at every pixel never appears in the image. \emph{Could we construct only the SES patches that will appear in the final image?} The difficulty is that we normally determine visibility by intersecting rays with patches after construction. To avoid constructing hidden patches, we first need to identify which atoms could affect the surface visible from the current view.

To address this problem, we propose ISSES (Image-Space Solvent-Excluded Surface). ISSES works backward from the first intersection that each pixel needs. Two quantities are available from the atoms alone. The atom and probe radii bound how far an atom can influence a patch. The first vdW hit bounds how far along a ray from outside the molecule the first SES hit can lie, because the vdW spheres lie inside the SES. We start patch construction wherever an atom's reach overlaps that part of a viewing ray, including when the atom itself is hidden. We validate the resulting probes against their full local atom neighborhoods and render the nearest surviving intersection.

ISSES constructs the SES in $2.79$--$19.61$~ms on representative views of three molecular dynamics trajectories and two static structures, with low peak GPU memory use. In a fixed-view scaling test, adding atoms behind the visible surface increased construction time and memory only modestly. First-hit depths and pixel coverage closely match the ground truth.

We make three contributions.
\begin{itemize}
\item \textbf{A conservative geometric test for visible SES construction.} For camera rays starting outside the solvent-excluded volume, we combine the depth of the first vdW hit with a bound on each atom's geometric reach. We prove that the test retains the atoms needed to form or clip visible patches, including occluded atoms.
\item \textbf{An image-space algorithm for analytical SES visualization.} ISSES applies the test to the current view before constructing patches. It validates probes in the full 3D neighborhoods of the selected atoms, builds the corresponding analytical patches, and ray-casts them to find the first valid hit at each pixel.
\item \textbf{Implementation and experimental validation.} We implement ISSES in an OpenGL molecular renderer and demonstrate fast SES construction, low peak GPU memory use, and high first-hit accuracy on dynamic and static datasets.
\end{itemize}

%-------------------------------------------------------------------------
\section{Related work}

\paragraph*{Object-space analytical SES.}
A surface that can be inspected from any angle must describe how the rolling probe touches the atoms and where the resulting patches end~\cite{Connolly83}. Reduced-surface methods and contour buildup (CB) recover these contacts from the atom coordinates~\cite{Sanner96,Totrov96}. For trajectories, incremental updates reuse contacts across frames~\cite{Krone09}, while parallel construction and more compact GPU data structures reduce the cost of rebuilding them~\cite{Lindow10,Krone11,Schaefer19}. The resulting geometry can be ray cast with explicit clipping at patch boundaries~\cite{Rau19} or sampled along grid rays to produce a reusable mesh~\cite{Mazzeo26}. Object-space representations also support tasks that require more than the frontmost surface, such as changing the probe radius or inspecting internal cavities~\cite{Manak17,Jurcik16}. SESDF uses a distance formulation of SES singularities~\cite{Quan16} to construct a complete surface or a simplified exterior~\cite{Sesdf24}. Even the exterior can extend well beyond a close-up. ISSES uses the current camera rays to decide which atoms should initiate patch construction after a coordinate update.

\paragraph*{Grid-based and neural implicit SES.}
A sampled distance field supports mesh extraction from a voxel grid~\cite{Xu09,Martinez19,Siesta23}. Hermosilla et al.~\cite{Hermosilla17} compute a coarse SES distance field on the GPU, render it by ray marching, and progressively refine the field on finer grids. Lindow et al.~\cite{Lindow14} use grid sampling to approximate the ligand excluded surface (LES), which generalizes the SES by replacing the spherical probe with the ligand's vdW spheres. The choice of where to sample can itself depend on the view. DeepSES, for example, predicts SES distances from a vdW distance field and limits inference to visible regions near the surface~\cite{DeepSES25}. Here the view determines which field values to compute. In ISSES it determines which atoms can contribute to the first intersection with an analytical patch. We then intersect the camera rays with those patches directly.

\paragraph*{Visibility-driven molecular surface rendering.}
Depth and spatial support can both reduce the work associated with a pixel. Depth pyramids can cull occluded atom glyphs~\cite{Grottel10}, and the first vdW hit can bound per-pixel atom lists for Gaussian surfaces~\cite{Bruckner19}. Expanded atomic spheres limit candidate pairs in object space~\cite{Varshney94} and can also be used along a viewing ray. Parulek and Viola~\cite{Parulek12} enlarge atom spheres by twice the probe radius to find atoms that affect implicit SES evaluation at a ray sample. Projecting these spheres also gives per-pixel atom lists for blending molecular surface representations~\cite{Parulek14}.

For analytical SES construction, visibility introduces a further dependency. A probe can clip a visible patch even when the atoms supporting that probe are occluded. Krone et al.~\cite{Krone10} use GPU visibility tests to select atoms and reduced-surface faces, then search boundary edges for occluded neighboring faces whose probes can clip visible concave patches. ISSES tests these support spheres against whole ray segments bounded by vdW depth before building neighbor lists or patches.

%-------------------------------------------------------------------------
\section{SES construction}
\label{sec:ses_construction}

\begin{figure*}[!t]
\centering
\includegraphics[width=0.99\textwidth]{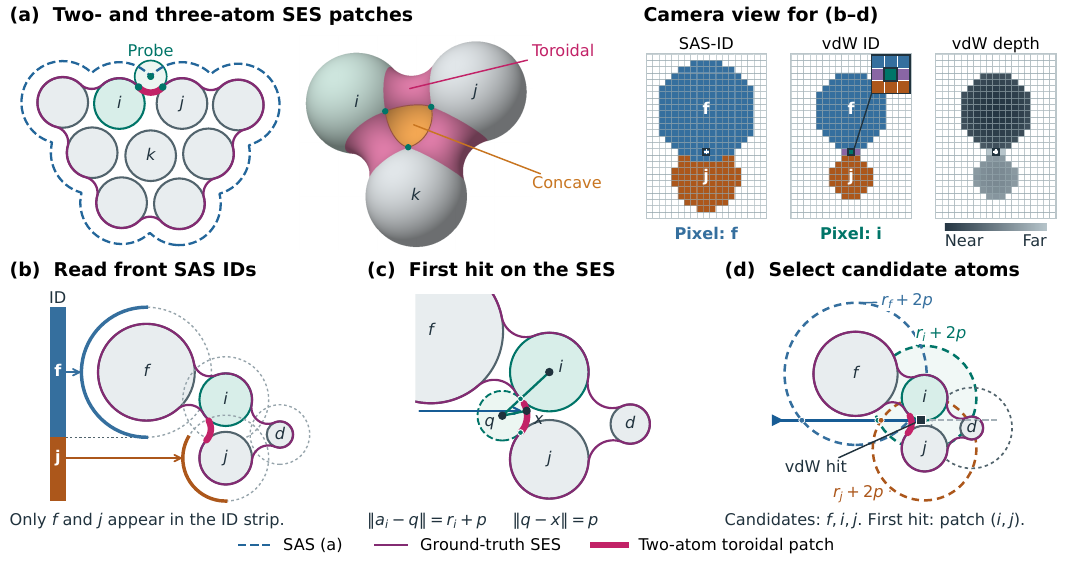}
\caption{\textbf{(a) Two- and three-atom SES patches.} Left, the SAS (dashed blue) and SES (purple) in cross section. Right, an oblique view isolates atoms $i,j,k$. A radius-$p$ probe sweeps out a pink toroidal patch for each pair. Each patch shares an arc with the orange concave patch formed where the probe touches all three atoms.
\textbf{(b) SAS-ID image.} Only $f$ and $j$ appear in the SAS-ID image. At the marked pixel, the ray hits the expanded sphere of $f$ first (SAS-ID $f$). It passes below the unexpanded sphere of $f$ and first reaches the vdW sphere of $i$ (vdW ID $i$). The inset magnifies the $3\times3$ vdW ID neighborhood around the marked pixel (teal, $i$). Purple denotes $d$.
\textbf{(c) Visible SES.} In the planar construction shown in (b--d), a radius-$p$ disk rolls around the atom disks. The probe centered at $q$ touches $i$ and $j$ at the two green dots. The camera ray passes below $f$ and first meets the SES at $x$ on the pink arc between those contacts. The green segments connect the center $a_i$ of atom $i$ to $q$ and $q$ to $x$.
\textbf{(d) ISSES selection.} The vdW depth at the marked pixel sets the end of the ray segment (black square). White pixels have no hit. The blue, green and orange dots mark where the ray enters the support balls of $f$, $i$ and $j$, respectively. All three atoms are selected. Intersecting the ray with the candidate SES patches gives the first valid hit at $x$ on the $(i,j)$ patch in (c).}
\label{fig:isses_method_overview}
\end{figure*}

We first describe the basic procedure for full-molecule SES construction. The surface is built from contacts between the atoms and a spherical probe of radius $p$ that rolls over them~\cite{Connolly83}. For atom $i$, with center $a_i$ and van der Waals radius $r_i$, contact occurs when the probe center $q$ lies on the expanded sphere of radius $r_i+p$. Only the exposed portions of that sphere are available to the probe, since the probe overlaps another atom whenever $q$ lies inside that atom's expanded sphere. Together, these exposed portions form the solvent-accessible surface (SAS), shown as a dashed blue curve in Figure~\ref{fig:isses_method_overview}a. Table~\ref{tab:algorithm_notation} lists the notation used in both algorithms.

\begin{table}[!t]
\centering
\caption{Notation for full-molecule SES construction and the view-dependent ISSES algorithm.}
\label{tab:algorithm_notation}
\small
\begin{tabularx}{\columnwidth}{@{}l@{\hspace{0.8em}}X@{}}
\toprule
\textbf{Notation} & \textbf{Description}\\
\midrule
$A$ & Set of atoms, indexed by $i,j,k$.\\
$a_i,r_i$ & Center and van der Waals radius of atom $i$.\\
$q,p$ & Probe center and probe radius.\\
$E_i$ & Expanded ball $B(a_i,r_i+p)$ used to find probe contacts.\\
$\partial X,\operatorname{int}(X)$ & Boundary and interior of the set $X$, respectively.\\
$X\setminus Y$ & Set difference, removing $Y$ from $X$.\\
$B(a_i,r_i+2p)$ & Support ball used to select atom $i$ for the current view.\\
$N=\mathcal N(i)$ & Neighbors of $i$ whose expanded balls overlap its own.\\
$K$ & Remaining neighbors $N\setminus\{j\}$ for the pair $(i,j)$.\\
$F_i,T_i$ & Exposed part of $\partial E_i$ and its radial projection onto the vdW sphere of $i$.\\
$C,U$ & Probe circle $\partial E_i\cap\partial E_j$ and its unblocked arcs.\\
$V$ & Triple-contact probe centers. Algorithm~\ref{alg:isses} filters candidates by retaining $V\cap U$.\\
$\mathcal P,\mathcal Q$ & Set of SES patches and set of clipping probe centers.\\
\midrule
$r_u(t),I$ & Point at depth $t$ on the ray for pixel $u$, and the ray's clipping interval.\\
$D,D_u$ & vdW depth image and first-hit depth at pixel $u$ ($+\infty$ for a miss or an interior slice).\\
$L_u$ & Ray segment $r_u(I\cap(-\infty,D_u])$ used for atom selection.\\
$\mathcal F$ & Set of depth-bounded tile frusta enclosing the ray segments.\\
$S$ & Atoms whose support balls intersect at least one frustum in $\mathcal F$.\\
$H$ & Ray--patch hit depths at pixel $u$. After clipping, $\min H$ gives the first surviving hit depth if $H\ne\varnothing$.\\
\bottomrule
\end{tabularx}
\end{table}

For each atom $i$, Algorithm~\ref{alg:full3d}, lines~\ref{ln:full-neighbors}--\ref{ln:full-contact}, finds its overlapping neighbors and removes the parts of its expanded sphere that lie inside their expanded balls. Each remaining probe center $q$ maps radially to a point of contact on the vdW sphere of $i$. These points form its contact patch.

For a neighboring pair $(i,j)$, line~\ref{ln:full-circle} intersects the two expanded spheres to find the circle $C$ on which a probe can touch both atoms. Lines~\ref{ln:full-others}--\ref{ln:full-arcs} trim the portions of $C$ blocked by other atoms. As the probe center moves along one of the surviving arcs in $U$, the arc on the probe between its two contact points sweeps out a toroidal patch (pink in Figure~\ref{fig:isses_method_overview}a). Line~\ref{ln:full-triples} intersects the surviving arcs with the expanded spheres of possible third atoms. Each resulting center in $V$ fixes a probe whose three contact directions bound a concave spherical triangle (orange). Lines~\ref{ln:full-patches}--\ref{ln:full-clips} collect the patches and retain the fixed probe centers for clipping.

\begin{algorithm}[!htb]
\caption{Full-molecule SES construction}
\label{alg:full3d}
\small
\algrenewcommand{\algorithmiccomment}[1]{\hfill\mbox{\footnotesize$\triangleright$~#1}}
\begin{algorithmic}[1]
\Require Atom set $A$ with centers $a_i$, radii $r_i$, and probe radius $p$
\Statex $E_i=B(a_i,r_i+p)$, where $B(a,s)$ is a closed ball.
\State $\mathcal P\gets\varnothing$, \quad $\mathcal Q\gets\varnothing$ \Comment{patches, clipping centers}
\For{each atom $i\in A$}
  \State $N\gets\{j\in A\setminus\{i\}:\|a_i-a_j\|<r_i+r_j+2p\}$\label{ln:full-neighbors} \Comment{neighbors}
  \State $F_i\gets\partial E_i\setminus\bigcup_{j\in N}\operatorname{int}(E_j)$ \Comment{exposed probe centers}
  \State $T_i\gets\{a_i+\tfrac{r_i}{r_i+p}(q-a_i):q\in F_i\}$ \Comment{project onto vdW sphere}
  \State Add nonempty $T_i$ to $\mathcal P$\label{ln:full-contact}
  \For{$j\in N$ with $j>i$ and circle $C=\partial E_i\cap\partial E_j$}\label{ln:full-circle}
    \State $K\gets N\setminus\{j\}$\label{ln:full-others} \Comment{other neighbors}
    \State $U\gets C\setminus\bigcup_{k\in K}\operatorname{int}(E_k)$ \Comment{unblocked probe arcs}\label{ln:full-arcs}
    \State $V\gets U\cap\bigcup_{k\in K,\,k>j}\partial E_k$ \Comment{three-atom probe centers}\label{ln:full-triples}
    \State Add toroidal patches from $U$ to $\mathcal P$\label{ln:full-patches}
    \State Add concave patches from $V$ to $\mathcal P$
    \State Add the centers in $V$ to $\mathcal Q$\label{ln:full-clips}
  \EndFor
\EndFor
\State \Return $(\mathcal P,\mathcal Q)$ \Comment{use $\mathcal Q$ to clip reentrant patches}
\end{algorithmic}
\end{algorithm}

Algorithm~\ref{alg:full3d} searches for atom pairs and triples throughout the molecule. For a single view, we can reduce the number of geometric tests by using the SAS image to propose a smaller set of candidates before building SES patches. The SAS can be drawn directly from the probe-expanded spheres. A seam between two exposed spheres traces probe centers that touch both atoms, and a junction of three spheres marks a triple contact. The SAS-ID image records the frontmost atom ID at each pixel. Across a visible seam, neighboring pixels with different IDs suggest an atom pair, and a pixel neighborhood near a three-sphere junction can contain all three IDs.

Our \emph{Pure SAS-ID} variant uses a $3\times3$ neighborhood, the smallest centered square covering all eight neighbors and capturing horizontal, vertical, and diagonal ID changes. It checks distinct-ID pairs for overlap and intersects the retained spheres (line~\ref{ln:full-circle}). For triples, it estimates the fixed probe center from SAS depth, bypassing the arc--sphere tests in line~\ref{ln:full-triples}. Ray--patch intersections give the first hit. The \emph{SAS-ID only} control (Section~\ref{sec:construction_controls}) selects pairs from the image and reconstructs probe centers in 3D.

Figure~\ref{fig:isses_method_overview}b shows what this image loses. The three camera images at the top right share a viewpoint and pixel grid. The center of the marked pixel on the image plane determines a viewing ray for this camera, shown from the side in (c) and (d) running from left to right. In the SAS-ID image, the ray first meets the expanded sphere of $f$, so the pixel records $f$. Only $f$ and $j$ appear anywhere in that image. In (c), the same ray first meets the SES on the pink arc swept out by a probe touching $i$ and $j$. The camera sees the arc even though the corresponding SAS seam is hidden. Since $i$ appears nowhere in the SAS-ID image, enlarging the pixel neighborhood cannot recover the pair $(i,j)$. Atom selection must therefore account for hidden atoms that can support a visible patch.

%-------------------------------------------------------------------------
\section{ISSES: Depth-bounded construction for visible SES patches}
\label{sec:isses}

In opaque SES rendering, the first SES patch a camera ray encounters determines the pixel value. The distance along the ray to this intersection is the first-hit depth. Patches farther along the ray are hidden at that pixel and can be skipped. An upper bound is a depth guaranteed to be at or beyond the first hit. If we can compute one for each pixel before constructing patches, we can exclude atoms whose geometric reach lies entirely beyond the bound for that ray. This reduces the number of atoms that initiate neighborhood queries and patch construction. ISSES obtains the bound from the first van der Waals (vdW) hit. Every vdW ball lies inside the solvent-excluded volume, so a ray starting outside that volume reaches the SES at or before its first vdW hit. ISSES builds and ray-casts candidate patches from the selected atoms (Algorithm~\ref{alg:isses}).

\begin{algorithm}[!htb]
\caption{ISSES view-dependent SES construction and rendering}
\label{alg:isses}
\small
\algrenewcommand{\algorithmiccomment}[1]{\hfill\mbox{\footnotesize$\triangleright$~#1}}
\begin{algorithmic}[1]
\setlength{\baselineskip}{9.5pt}
\Require Atoms $A$, probe radius $p$, pixel rays $r_u$, clip interval $I$
\Statex $E_i=B(a_i,r_i+p)$, where $B(a,s)$ is a closed ball.
\For{each coordinate or view update}
  \State $D\gets\operatorname{vdWDepth}(A)$ \Comment{$D=+\infty$ for interior slices}\label{ln:vdw}
  \State Build tile frusta $\mathcal F$ from segments $L_u=r_u(I\cap(-\infty,D_u])$
  \State $S\gets\{i\in A:\exists F\in\mathcal F,\ B(a_i,r_i+2p)\cap F\ne\varnothing\}$ \Comment{select atoms}\label{ln:select}
  \State $\mathcal P\gets\operatorname{AtomPatches}(S)$,\quad $\mathcal Q\gets\varnothing$ \Comment{contact patches}
  \For{each selected atom $i\in S$}\label{ln:atomloop}
    \State $N\gets\mathcal N(i)$ over $A$ \Comment{Eq.~\eqref{eq:neighbors}}
    \For{$j\in N$ with circle $C=\partial E_i\cap\partial E_j$}
      \State $K\gets N\setminus\{j\}$,\quad $V\gets C\cap\bigcup_{k\in K}\partial E_k$ \Comment{candidate centers}\label{ln:centers}
      \State $U\gets C\setminus\bigcup_{k\in K}\operatorname{int}(E_k)$ \Comment{unblocked probe arcs}\label{ln:validate}
      \State $V\gets V\cap U$ \Comment{retain valid centers}\label{ln:valid-centers}
      \State Add toroidal ($U$) and concave ($V$) patches to $\mathcal P$\label{ln:patches}
      \State Add the validated centers in $V$ to $\mathcal Q$ for clipping\label{ln:clipping}
    \EndFor
  \EndFor
  \For{each pixel $u$}\label{ln:pixel}
    \State $H\gets\{t\in I:r_u(t)\in\mathcal P\}$ \Comment{ray--patch hits}
    \State $H\gets\{t\in H:\forall q\in\mathcal Q,\ \|r_u(t)-q\|\ge p\}$ \Comment{clip hits}
    \State Set pixel $u$ to $r_u(\min H)$ if $H\ne\varnothing$, else background\label{ln:hit}
  \EndFor
\EndFor
\end{algorithmic}
\end{algorithm}

\paragraph*{View-dependent atom selection.}
The visible hit $x$ is the first SES intersection along the camera ray. The green segments in Figure~\ref{fig:isses_method_overview}c join atom center $a_i$ to probe center $q$ and $q$ to $x$. Their lengths are $r_i+p$ and $p$, respectively, because the probe touches atom $i$ and $x$ lies on the probe surface. The triangle inequality gives
\begin{equation}
\|x-a_i\|\leq \|x-q\|+\|q-a_i\|\leq r_i+2p.
\label{eq:support}
\end{equation}
We define atom $i$'s \emph{support ball} with center $a_i$ and radius $r_i+2p$.

Using the front SAS depth as the ray limit would end the search too early even for a single atom. A ray aimed at its center first meets the expanded sphere, then the SES on the atom itself. For exterior views, rendering vdW spheres gives $t_{\mathrm{vdW}}=D_u$, the first vdW hit depth along pixel ray $r_u$. The near and far limits define $I=[t_{\mathrm{near}},t_{\mathrm{far}}]$. If the ray hits the SES in $I$, its first hit has depth $t^*$ and position $x=r_u(t^*)$. The depth limit and search segment are
\begin{equation}
t^*\leq t_{\mathrm{lim}}=\min(t_{\mathrm{vdW}},t_{\mathrm{far}}),\qquad
L_u=r_u([t_{\mathrm{near}},t_{\mathrm{lim}}]).
\label{eq:depth_bound}
\end{equation}
Here $t_{\mathrm{vdW}}=+\infty$ if the ray misses all vdW spheres. When a clipping plane cuts through the molecule, we use the full interval $[t_{\mathrm{near}},t_{\mathrm{far}}]$ to include exposed cavity walls.

Lines~\ref{ln:vdw}--\ref{ln:select} of Algorithm~\ref{alg:isses} select atoms whose support balls intersect at least one segment $L_u$ from Equation~\eqref{eq:depth_bound}. In Figure~\ref{fig:isses_method_overview}d, the black square marks the first vdW hit on $i$ and the end of $L_u$. The ray passes below the vdW sphere of $f$ and above that of $j$. The segment $L_u$ intersects the support balls of $f$, $i$, and $j$, so ISSES selects all three atoms. The support ball of $d$ misses $L_u$, so $d$ is excluded from this ray's candidates.

The same test retains atoms that support a clipping probe. If a probe centered at $q$ removes a candidate hit $y$ on $L_u$, then $y$ lies inside the probe, with $\|y-q\|<p$. The bound in Equation~\eqref{eq:support} places $y$ inside the support ball of every atom tangent to that probe.

To test many rays together, we project each support ball onto the image and compare it with the depth bounds in the tiles it overlaps. Each tile uses the farthest ray limit among its pixels. This can select extra atoms near a depth discontinuity, but it preserves every atom that an individual ray would select.

\paragraph*{Candidate patch construction.}
In Figure~\ref{fig:isses_method_overview}d, the ray selects $f$, $i$ and $j$ as starting points for patch construction. Which probe positions are possible around them still depends on nearby atoms. For each selected atom $i$ (Algorithm~\ref{alg:isses}, lines~\ref{ln:atomloop}--\ref{ln:centers}), we therefore query the spatial index of all atoms for neighbors whose probe-expanded spheres overlap its own,
\begin{equation}
\mathcal N(i)=\{j\ne i:\|a_i-a_j\|<r_i+r_j+2p\}.
\label{eq:neighbors}
\end{equation}
For each $j\in\mathcal N(i)$, we intersect the expanded spheres of $i$ and $j$. If they meet in a circle, we obtain the candidate probe path for that pair. We then intersect this circle with the expanded sphere of each remaining neighbor. Each intersection point gives a candidate probe center for a three-atom patch. For the pair $(i,j)$ in the figure, $d$ belongs to $\mathcal N(i)$ even though its support ball misses the marked ray segment. In the three-dimensional construction, line~\ref{ln:centers} therefore also tests the probe circle against the expanded sphere of $d$ for a possible third contact. The same neighborhood also contains every potential blocker. A probe touching $i$ has its center on the expanded sphere of $i$. If another atom obstructs that probe, its expanded sphere must contain the probe center and thus overlap the expanded sphere of $i$.

\paragraph*{Probe validation and first-hit rendering.}
For a candidate probe centered at $q$ to clear a neighboring atom $k$ of center $a_k$ and radius $r_k$, their separation must satisfy
\begin{equation}
\|q-a_k\|\geq r_k+p.
\label{eq:probe_clearance}
\end{equation}
Lines~\ref{ln:validate}--\ref{ln:valid-centers} of Algorithm~\ref{alg:isses} trim the probe path and filter the candidate centers against the full neighborhood. On the far side of $(i,j)$, any part of the probe circle inside the expanded sphere of $d$ corresponds to a probe that overlaps $d$. We discard that part of the circle and any candidate centers on it. In Figure~\ref{fig:isses_method_overview}c, the probe at $q$ clears $d$ and the other neighbors, so the arc through $x$ survives. Lines~\ref{ln:patches}--\ref{ln:clipping} construct the patches from the surviving arcs and triple probe centers and collect the clipping probes.

For each pixel (Algorithm~\ref{alg:isses}, lines~\ref{ln:pixel}--\ref{ln:hit}), we intersect its ray with the atom sphere for a contact patch, the probe sphere for a concave patch, or the torus for a toroidal patch. Substituting the ray into the sphere or torus equation gives a quadratic or quartic equation in ray depth, respectively. We keep only roots in the clip interval whose points lie on the patch. A hit inside a valid clipping probe lies in space swept by solvent, so we discard it. The nearest surviving intersection determines the visible patch. For the marked pixel, this is $x$ on the pink arc in Figure~\ref{fig:isses_method_overview}c, formed by a probe touching $i$ and $j$.

%-------------------------------------------------------------------------
\section{Implementation}

To evaluate ISSES, we implemented a molecular renderer in C++ and GLSL using OpenGL. Given atomic positions, radii, and a camera view, the renderer uses analytical ray casting to draw the visible solvent-excluded surface. Compute shaders select atoms and construct the surface patches. For each patch, the rasterizer identifies the pixels covered by its projection, and the fragment shader tests the corresponding rays for intersections. The construction and rendering stages share GPU buffers containing the atom, pair and probe records. To improve SES construction efficiency, we streamline atom upload and selection and prune blocked probe sectors, with tighter bounds reducing ray--patch intersection work during rendering.

\paragraph*{Atom upload and selection.}
After uploading the atomic positions and radii to the GPU, the renderer draws every fourth atom in a depth-only pass. This lets the GPU reject occluded fragments early when it draws all atoms to record the nearest vdW atom ID and depth at each pixel. For each $8\times8$ pixel tile, the compute shader uses the maximum view-axis depth to limit the tile's viewing frustum and selects atoms whose support balls intersect the resulting volume. A spatial grid over all atoms provides the full neighborhood of each selected atom.

\paragraph*{Probe construction.}
The construction shaders mark fully blocked sectors of each probe circle and test candidate centers for three-atom probes only in the remaining sectors. A fully blocked circle needs no further tests. When all three supporting pairs can produce the same probe, only one pair emits it.

\paragraph*{Ray--patch intersection.}
The renderer reuses the stored vdW IDs and depths for contact patches and uses the vdW depth to bound the ray interval where applicable. For large toroidal and concave patch projections, conservative screen-space bounds reduce the number of rays tested. A spatial grid limits clipping tests to probes near each candidate hit. We use double precision to test probe clearance near tangency and to verify hits near concave patch boundaries. When a long ray or large camera coordinates would lead to roundoff, the renderer shifts the ray origin closer to the patch in double precision before computing the intersection. The depth test retains the nearest valid hit for shading.

%-------------------------------------------------------------------------
\section{Experimental setup}

\paragraph*{Hardware and timing.}
We ran the experiments on Windows~11 with an NVIDIA GeForce RTX~4090 GPU and an AMD Ryzen Threadripper PRO 3995WX CPU. We report median frame latency from submission of updated coordinates to completion of the GPU draw, including SES construction and geometry transfer.

\paragraph*{Ground Truth.}
We use the first-hit depths and normals from our independent CPU ray caster as ground truth. The ray caster applies double-precision sphere tracing~\cite{Hart96} to the distance-based implicit SES formulation of Quan and Stamm~\cite{Quan16}. The CPU and tested renderers use the same atom positions, radii, probe radius, and pixel rays. The strict accuracy audits use a hit tolerance of $10^{-9}$~\AA{}. Depths and normals are stored in single precision for comparison.

\paragraph*{Metrics.}
The main comparison uses four metrics. \emph{Time} is the median native SES construction time per build, measured until the geometry or implicit field is ready. \emph{Mem} is the peak per-process GPU memory sampled during construction, including the GPU context, scratch buffers, and resident output.

We pool pixel samples across all matched images to compute the two accuracy metrics. \emph{MAE} is the mean absolute difference in first-hit ray distance over pixels hit by both the ground truth and the tested renderer. \emph{Wrong} measures coverage disagreement. It is the percentage of pixels hit by either renderer that are missed hits (ground truth only) or extra hits (tested renderer only).

\begin{table}[t]
\centering
\caption{Datasets for the main comparison and the YiiP trajectory audit. Atom counts exclude solvent and hydrogen.}
\label{tab:datasets}
\scriptsize
\setlength{\tabcolsep}{3pt}
\begin{tabular*}{\columnwidth}{@{}l@{\extracolsep{\fill}}lr@{}}
\toprule
Dataset & System & Atoms \\
\midrule
\multicolumn{3}{@{}l}{\textbf{Dynamic trajectories}} \\
Sec61~\cite{Javanainen23} & Translocon + membrane & $100{,}037$ \\
Chromatin~\cite{Chromatin24} & 13-nucleosome assembly & $226{,}954$ \\
Microtubule~\cite{Igaev22,Igaev25GDP} & GDP plus-end trajectory & $556{,}391$ \\
YiiP~\cite{Fan19} & Transporter + membrane & $16{,}228$ \\
\addlinespace[3pt]
\multicolumn{3}{@{}l}{\textbf{Static structures}} \\
HK97~\cite{HK97pdb} & Capsid (1OHG, assembly 1) & $903{,}840$ \\
P22~\cite{P22pdb} & Capsid (5UU5, assembly 1) & $1{,}379{,}700$ \\
\bottomrule
\end{tabular*}
\end{table}

\begin{figure*}[t]
\centering
\includegraphics[width=\textwidth]{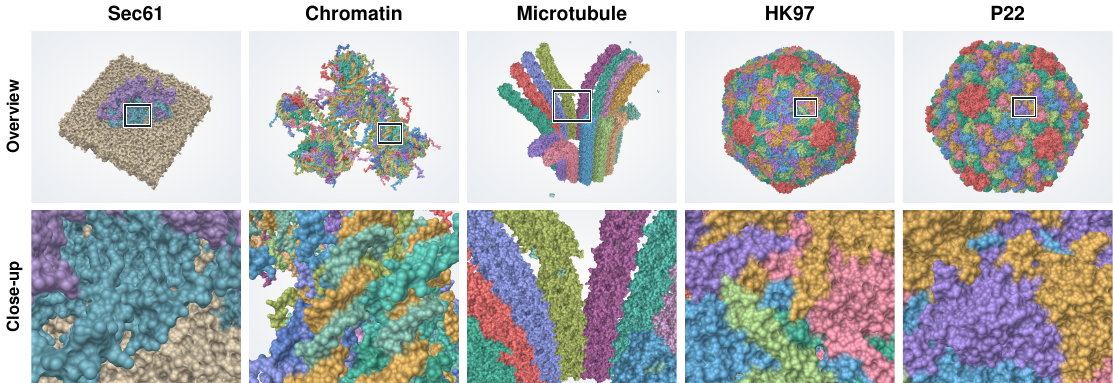}
\caption{ISSES renderings of the five main-comparison datasets. Each column shows an overview (top) and a close-up of the same conformation (bottom). The boxes mark the regions shown in the close-ups.}
\label{fig:isses_datasets}
\end{figure*}

\paragraph*{Datasets.}
The main comparison uses five datasets, with three MD trajectories and two static assemblies (Table~\ref{tab:datasets}). Figure~\ref{fig:isses_datasets} shows an overview and a close-up of each. Sec61 provides a view into a protein-conducting channel surrounded by a lipid membrane. The chromatin dataset shows how DNA and histones pack together in a 13-nucleosome assembly. The GDP-bound microtubule trajectory captures protofilaments splaying at the plus end. The source simulations ran for $1{,}000{,}000{,}000$ integration steps for Sec61, $100{,}000{,}000$ for chromatin, and $636{,}625{,}000$ for the microtubule. The mature HK97 capsid provides a large protein shell for testing different views of a static structure. The larger P22 capsid also serves as the fixed-view scaling test.

Each playback step in the ISSES viewer loads the coordinates for one saved conformation. The Sec61 playback input contains $1{,}001$ conformations spaced $2$~ns apart, and the chromatin input contains $2{,}000$ conformations spaced $100$~ps apart~\cite{Kreysing26}. For the microtubule playback, we selected 480 conformations spanning $0$ to $1{,}626$~ns, with $3.0$ or $3.5$~ns between successive updates.

We use the YiiP transporter and its lipid membrane for a separate test of continuous playback and first-hit accuracy. The deposited segment spans $1$--$10$~ns, corresponding to $4{,}500{,}000$ MD integration steps. We load all 901 saved conformations at $10$~ps intervals and compare each fixed-camera image with the CPU reference.

The main comparison, fixed-view scaling test, and end-to-end timing runs use a resolution of $3840\times2160$ pixels. The accuracy comparison in Table~\ref{tab:shared_comparison} uses 36 matched images per dataset. Each trajectory contributes three windows of 12 consecutive saved frames, with the camera fixed within each window. The Sec61 windows start at $96$, $988$, and $1{,}978$~ns with $2$~ns between frames. The microtubule windows start at $0$, $810$, and $1{,}350$~ns with $0.5$~ns between frames. For chromatin, the windows begin at saved frame indices 24, 994, and 1988 (zero-based), with $100$~ps between frames. Each static assembly contributes 12 poses along each of three camera paths (front-facing, side, and oblique). We pool the pixels across the 36 images to compute MAE and Wrong. Each dynamic timing run uses 12 consecutive coordinate updates.

\paragraph*{Baselines.}
The main comparison uses the same atom positions and radii, a $1.4$~\AA{} probe, and matched camera rays for every method. We retain each baseline's native construction code and use common display code for outputs of the same type. The ISSES ray caster draws analytical patches, a shared rasterizer draws triangle meshes, and a field renderer finds the first zero crossing of the trilinearly interpolated field. Constructors that run in a separate executable pass their geometry or field to the display through an adapter. We measure native construction time separately from geometry handoff and drawing.

\textit{CPU construction.} MegaMol's Incremental RS~\cite{Krone09} uses a zero atom-displacement threshold and exports its analytical patches for ray casting. The chromatin runs and the microtubule accuracy run use multiple seeds to initialize disconnected components. NanoShaper 1.5~\cite{Mazzeo26} uses eight CPU threads, a $0.5$~\AA{} grid, and accurate triangulation. We rasterize its exported mesh in the common display.

\textit{GPU construction.} We integrate the upstream CUDA kernels of SESDF~\cite{Sesdf24} in complete-surface mode and bind the resulting geometry buffers directly to our OpenGL renderer. Both contour-buildup methods export analytical patches to our ray caster. CB (Krone)~\cite{Krone11} uses the MegaMol implementation with corrected buffer allocation and grid bounds and 64 atom-neighbor slots. CB (Jur\v{c}\'{i}k)~\cite{Jurcik16} uses a capacity-extended build with a $64^3$ grid and 128 neighbor slots per atom.

The Windows port of Visible RS~\cite{Krone10} retains the $512\times288$ OpenGL visibility passes and CUDA geometry kernels, then transfers geometry to our ray caster through shared memory. SiESTA-Surf~\cite{Siesta23} generates meshes on a $0.25$~\AA{} grid with one smoothing pass. We rasterize its meshes with the same display used for NanoShaper. DeepSES~\cite{DeepSES25} uses FP16 TensorRT inference to generate a $512^3$ field. We time its GPU-resident construction and export fields for first-hit comparisons.

%-------------------------------------------------------------------------
\section{Results}

\begin{table*}[!t]
\centering
\caption{Comparison of ISSES, eight baselines, and two internal controls on five datasets at a resolution of $3840\times2160$ pixels. Time (ms) and peak GPU memory (Mem, MiB) are measured for representative views. For the internal controls, Time is the median over 36 samples and Mem is the peak at the first sample. Values above $1{,}000$ are rounded down to whole thousands (k). MAE (\AA) measures depth error at shared hits, and Wrong (\%) measures coverage disagreement. Both pool 36 matched images per dataset. Dashes indicate an incomplete accuracy run. Fail in Time indicates an incomplete representative timing run. OOM indicates that a required allocation exceeds GPU capacity. Bold marks nonzero column minima.}
\label{tab:shared_comparison}
\fontsize{7.2}{9}\selectfont
\setlength{\tabcolsep}{0.8pt}
\resizebox{\linewidth}{!}{%
\begin{tabular}{@{}l@{\hskip3pt}*{4}{rrrr@{\hskip4pt}}rrrr@{}}
\toprule
 & \multicolumn{4}{c}{Sec61} & \multicolumn{4}{c}{Chromatin} & \multicolumn{4}{c}{Microtubule} & \multicolumn{4}{c}{HK97} & \multicolumn{4}{c}{P22} \\
Atoms & \multicolumn{4}{c}{100k} & \multicolumn{4}{c}{226k} & \multicolumn{4}{c}{556k} & \multicolumn{4}{c}{903k} & \multicolumn{4}{c}{1379k} \\
\cmidrule(lr){2-5}\cmidrule(lr){6-9}\cmidrule(lr){10-13}\cmidrule(lr){14-17}\cmidrule(lr){18-21}
Method & Time & Mem & MAE & Wrong & Time & Mem & MAE & Wrong & Time & Mem & MAE & Wrong & Time & Mem & MAE & Wrong & Time & Mem & MAE & Wrong \\
\midrule
\multicolumn{21}{@{}l}{\textbf{CPU construction}} \\
Incremental RS~\cite{Krone09} & 9k & CPU & 0.561 & 2.22 & 107k & CPU & 0.014 & 3.81e-3 & Fail & CPU & -- & -- & 14k & CPU & 0.0625 & 1.5e-4 & 18k & CPU & 0.0607 & 0 \\
NanoShaper~\cite{Mazzeo26} & 4k & CPU & 0.0984 & 0 & 12k & CPU & 0.159 & 0.0678 & 75k & CPU & 0.131 & 0.0371 & 38k & CPU & 0.109 & 6.5e-5 & 55k & CPU & 0.0601 & 0 \\
\midrule
\multicolumn{21}{@{}l}{\textbf{GPU construction}} \\
SESDF~\cite{Sesdf24} & 4.67 & 744 & 4.2e-5 & 1.8e-5 & 9.13 & 1k & 9.1e-5 & 1.03e-3 & 30.48 & 2k & 7.9e-5 & 1.84e-3 & 32.83 & 3k & 4.9e-5 & 4.81e-3 & 51.49 & 4k & 4.3e-5 & 2.0e-6 \\
CB (Krone)~\cite{Krone11} & 6.04 & 6k & 4.6e-4 & 0 & 15.00 & 15k & 2.1e-4 & 3.9e-5 & \multicolumn{4}{c}{OOM} & \multicolumn{4}{c}{OOM} & \multicolumn{4}{c}{OOM} \\
CB (Jur\v{c}\'{i}k)~\cite{Jurcik16} & 8.55 & 1k & 5.9e-5 & 3.3e-7 & 16.79 & 3k & 8.2e-5 & 0 & 43.46 & 6k & 1.1e-4 & 5.8e-7 & 58.72 & 9k & 1.08e-3 & 6.0e-6 & 90.87 & 14k & 3.8e-5 & 0 \\
Visible RS~\cite{Krone10} & 789 & 1k & 0.817 & 2.76 & 1k & 3k & 1.31 & 1.21 & 2k & 5k & 5.71 & 4.54 & 1k & 2k & 40.7 & 12.6 & 974 & 2k & 28.2 & 7.38 \\
SiESTA-Surf~\cite{Siesta23} & 11k & 1k & 0.262 & 0 & 34k & 1k & 0.361 & 0.128 & 140k & 2k & 0.290 & 0.0550 & 77k & 1k & 0.368 & 2.2e-4 & 114k & 1k & 0.192 & 0 \\
DeepSES~\cite{DeepSES25} & 45.32 & 3k & 2.13 & 0 & 65.86 & 3k & 6.37 & 2.76 & 40.50 & 6k & 9.56 & 3.44 & 41.03 & 3k & 4.43 & 1.34e-3 & 43.75 & 3k & 3 & 0 \\
\midrule
\multicolumn{21}{@{}l}{\textbf{Internal controls}} \\
Full-molecule Basic & 13.31 & 270 & \textbf{2.4e-5} & 0 & 39.46 & 337 & \textbf{5.3e-5} & 0 & 94.22 & 537 & \textbf{5.4e-5} & 0 & 169 & 728 & \textbf{4.1e-5} & 0 & 261 & 1k & \textbf{3.6e-5} & 0 \\
SAS-ID only & 9.07 & 238 & 1.32 & 8.34 & 9.08 & 277 & 4.02 & 4.79 & 55.73 & 383 & 5.22 & 5.28 & 12.58 & 485 & 9.31 & 3.48 & 18.87 & 635 & 14.6 & 3.97 \\
\midrule
\textbf{ISSES (ours)} & \textbf{2.79} & \textbf{213} & 3.2e-5 & 3.3e-7 & \textbf{3.70} & \textbf{221} & 5.4e-5 & 5.6e-5 & \textbf{19.61} & \textbf{294} & 6.6e-5 & 1.7e-6 & \textbf{5.23} & \textbf{258} & 4.5e-5 & 1.7e-6 & \textbf{7.09} & \textbf{299} & 4.2e-5 & 1.7e-6 \\
\bottomrule
\end{tabular}%
}

\end{table*}

\subsection{Main comparison}

Table~\ref{tab:shared_comparison} compares ISSES with eight baselines on five datasets and includes the two internal controls from Section~\ref{sec:construction_controls}. For the representative views, ISSES constructs the SES in $2.79$--$19.61$~ms. Its speedup over the fastest baseline on each dataset ranges from $1.55\times$ to $6.28\times$, and it uses $71$--$93\%$ less peak GPU memory during construction than SESDF.

The MegaMol implementation of CB (Krone) reserves $64\times64$ arc entries per atom, or $64$~KiB per atom for the arc buffer alone. This buffer would require $34.0$~GiB for the microtubule, $55.2$~GiB for HK97, and $84.2$~GiB for P22. Each allocation exceeds the RTX~4090's $24$~GiB capacity, so we mark these runs OOM during the memory check before construction.

Compared with the ground truth, ISSES and SESDF produce 144 and $19{,}969$ coverage mismatches, respectively, across the 180 matched images. In the comparison with external baselines, ISSES has the lowest MAE on Sec61, chromatin, the microtubule, and HK97 among completed runs. CB (Jur\v{c}\'{i}k) has a lower MAE than ISSES on P22 and matches the ground-truth coverage on chromatin and P22.

On Sec61, both SiESTA-Surf and DeepSES match the ground-truth coverage across all 36 images. However, their mean absolute first-hit depth errors are $0.26$ and $2.13$~\AA{}, respectively.

SiESTA-Surf samples the full molecule on a $0.25$~\AA{} grid and uses marching cubes to extract a mesh~\cite{Siesta23}. The first chromatin frame generates $77.0$ million triangles, which are copied to host memory for CPU Laplacian smoothing. Mesh extraction, transfer, and smoothing all contribute to the construction time. The triangles approximate the curved SES, and smoothing moves their vertices. Both can change where a ray first meets the surface.

DeepSES predicts SES distances on a grid, and we take the first zero crossing of the interpolated field as the hit~\cite{DeepSES25}. Prediction and grid sampling errors can shift this crossing along a ray, changing its depth while preserving the hit.

\subsection{First-hit accuracy on a continuous trajectory}

As atoms move, the probe contacts that define the SES can change between consecutive frames. An incorrectly retained probe can create a hole that lasts only one frame, making it easy to miss when sampling a trajectory. To catch these transient errors, we hold the camera fixed and compare every pixel of all 901 consecutive YiiP frames with the ground truth at a resolution of $960\times540$ pixels.

\begin{figure}[!t]
\centering
\includegraphics[width=\columnwidth]{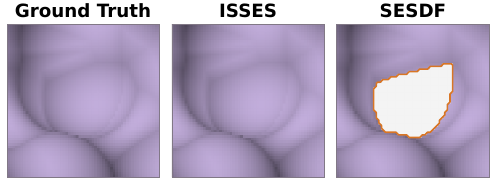}
\caption{Matched crops of the YiiP frame at $8.43$~ns. The orange outline encloses the 631 pixels missed by SESDF.}
\label{fig:yiip_transient}
\end{figure}

ISSES matches the ground-truth coverage on all $467{,}078{,}400$ rays, with a maximum first-hit depth error below $0.00135$~\AA{}. In the SESDF replay, the renderer retains a probe whose center lies just inside the expanded sphere of a fourth atom at $8.43$~ns. The probe clips two concave patches supported by lipid atoms, causing a hole of 631 pixels for one frame (Figure~\ref{fig:yiip_transient}).

\subsection{Scaling at a fixed view}

We vary the total atom count to compare how construction time and peak GPU memory scale across methods. With the camera fixed, the larger inputs add many atoms behind the visible SES patch, where they are hidden from view. The camera sees essentially the same SES surface at every input size.

\begin{figure*}[!t]
\centering
\includegraphics[width=0.96\textwidth]{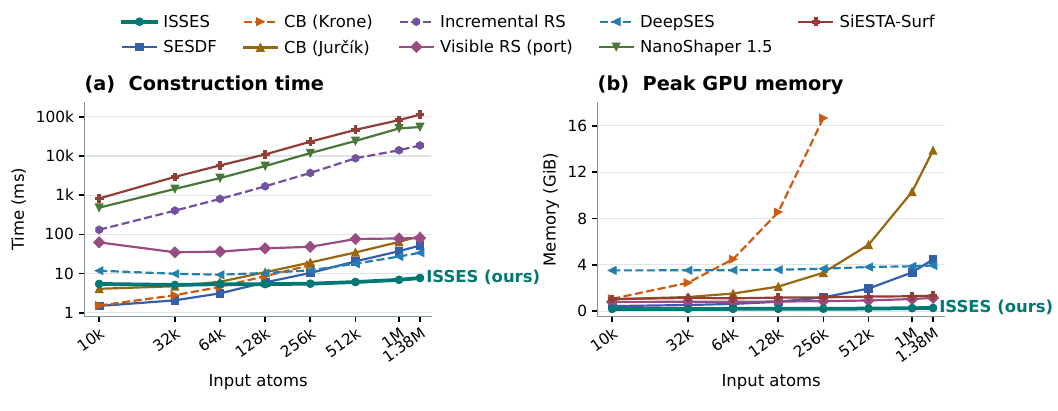}
\caption{Scaling for a fixed close-up of the P22 capsid. Starting from the visible surface patch, each input adds whole residues to the preceding one. (a) Median time to rebuild the SES. The CB (Krone) arc buffer exceeds 24~GiB from 512k atoms onward. (b) Peak GPU memory during construction. Incremental RS and NanoShaper use the CPU.}
\label{fig:construction_scaling}
\end{figure*}

For this test, we fix the camera and probe radius on a close-up of the P22 capsid~\cite{P22pdb} (Figure~\ref{fig:construction_scaling}). We grow the input from $10{,}001$ atoms to the complete $1{,}379{,}700$-atom capsid by adding whole residues in order of the distance from each residue's nearest atom center to the complete capsid's first SES hit on the central camera ray. To check that adding atoms preserved the visible surface, we compared the ISSES rendering at each of the eight input sizes with the full-capsid ground truth, pixel by pixel. The same pixels hit the SES in every comparison, and along each of those camera rays the distance to the first SES intersection differed from ground truth by at most $0.05$~\AA{}.

As the number of atoms increases by a factor of 138, ISSES construction time rises from $5.42$ to $7.68$~ms ($1.42\times$) and peak GPU memory rises from $208$ to $288$~MiB ($1.38\times$). SESDF construction time and memory grow by factors of $35.1$ and $10.1$, respectively. SESDF is faster through the 64k-atom sample. ISSES first takes less time at the 128k-atom sample ($5.36$~ms compared with $5.93$~ms for SESDF).

From the smallest input to the full capsid, CB (Jur\v{c}\'{i}k) takes $22.3$ times as long and uses $13.6$ times as much peak GPU memory. For CB (Krone), construction time rises from $1.52$ to $16.46$~ms and peak GPU memory rises from $1.07$ to $16.68$~GiB between the 10k- and 256k-atom samples. Its arc buffer alone exceeds the GPU's capacity at the 512k-atom sample.

Over the full range, construction time increases by factors of $143$, $115$, and $139$ for Incremental RS, NanoShaper, and SiESTA-Surf, respectively. SiESTA-Surf's peak GPU memory grows by a factor of $1.27$. The DeepSES and Visible RS time curves dip at the first few sizes before rising, ending at $2.87$ and $1.29$ times their initial values. Their peak GPU memory grows by factors of $1.12$ and $1.42$, respectively.

\subsection{End-to-end latency}
\label{sec:end_to_end}

To measure the cost of displaying a new trajectory frame, we time each update from coordinate submission to completion of the GPU draw. This interval includes transferring the coordinates, constructing the SES for the current view, and drawing the surface. The construction times in Table~\ref{tab:shared_comparison} end when the geometry or field is ready. We pool 24 update timings per scene from two runs of 12 updates each.

The median ISSES frame latencies are $25.19$~ms for Sec61, $25.15$~ms for chromatin, and $55.79$~ms for the microtubule plus end. In the same runs, GPU construction from the vdW depth pass through probe indexing takes a median of $1.96$, $2.65$, and $5.39$~ms, respectively. The corresponding 95th-percentile frame latencies are $25.76$, $25.33$, and $56.50$~ms. In each scene, the 95th percentile is less than $0.75$~ms above the median. The median GPU time for drawing the toroidal and concave patches together is about $21$~ms on Sec61 and chromatin and $47$~ms on the microtubule. Most of that increase comes from the concave-patch draw, which alone takes about $30$~ms on the microtubule.

\subsection{Comparison with full-molecule and SAS-ID construction}
\label{sec:construction_controls}

We compare ISSES with two controls based on the approaches in Section~\ref{sec:ses_construction}. \emph{Full-molecule Basic} follows Algorithm~\ref{alg:full3d} to construct SES patches from all atoms and draws them directly. \emph{SAS-ID only} takes candidate pairs from the SAS-ID image and reconstructs and validates their probes in 3D. ISSES selects candidate atoms using vdW depth and geometric support. All three methods share the executable, coordinate upload, cameras, and probe radius.

\begin{figure*}[!t]
\centering
\includegraphics[width=\textwidth]{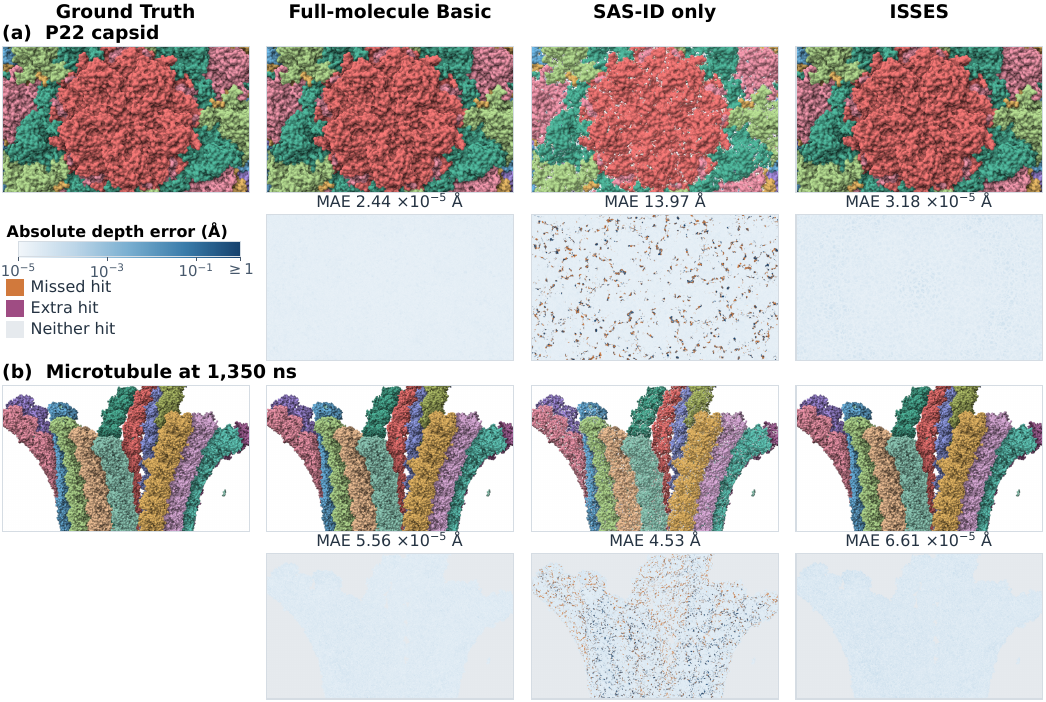}
\caption{First-hit comparison on (a) the P22 capsid and (b) the microtubule at $1{,}350$~ns. Each case shows matched renderings and absolute first-hit depth error maps for all three methods. The maps use the same logarithmic scale and distinguish misses from extra hits. MAE uses pixels hit by both the method and the ground truth in the full images.}
\label{fig:ablation_errors}
\end{figure*}

In both views in Figure~\ref{fig:ablation_errors}, Full-molecule Basic and ISSES match the ground-truth hit masks, and their first-hit MAEs are below $7\times10^{-5}$~\AA{}. SAS-ID only can omit atoms that are hidden in the SAS-ID image but support a visible SES patch. A missing patch can leave a gap or expose a deeper patch. SAS-ID only misses $313{,}539$ pixels on P22 and $282{,}190$ on the microtubule. Even where it hits the surface, its first-hit MAEs are $13.97$ and $4.53$~\AA{}, respectively.

Across the five datasets in Table~\ref{tab:shared_comparison}, Full-molecule Basic has the lowest MAE and matches the ground-truth coverage in all 180 images. SAS-ID only has coverage disagreement rates of $3.48$--$8.34\%$. On P22, the table reports construction times of $261$~ms for Full-molecule Basic and $7.09$~ms for ISSES, with peak GPU memory of about $1{,}000$ and $299$~MiB, respectively. ISSES records five coverage mismatches against ground truth.

%-------------------------------------------------------------------------
\section{Discussion}

\paragraph*{Visualization and whole-surface analysis.}
An opaque SES view is determined by the first surface intersection along each camera ray. The same query applies when a user rotates a static conformation or examines an evolving trajectory. ISSES uses the current view to choose where to construct patches, and validates candidate probes against their full local neighborhoods so that hidden atoms can still influence the visible surface. The fixed-camera P22 close-up illustrates the benefit for large assemblies (Figure~\ref{fig:construction_scaling}). Adding atoms behind the visible surface leaves the rendered SES nearly unchanged, with small increases in construction time and peak GPU memory. Global measurements, such as computing the total SES area or enumerating all buried cavities, require the full surface. Regions hidden from the current view contribute to these results, so the SES must be available independently of the camera.

\paragraph*{Construction and rendering costs.}
Each coordinate update rebuilds the spatial index over the full atom set $A$, which takes $O(|A|)$ work. At wide zoom levels, many atoms can project to less than a pixel, and the conservative tile depth bounds can retain nearly as many atom pairs as full-molecule construction. The ISSES algorithm focuses on reducing SES construction work. Accelerating the rendering of the resulting SES patches could further reduce end-to-end latency.

\paragraph*{Future work.}
An extension of ISSES could link changes in the rendered surface to the atoms that shape it. The renderer could record the atoms that support each patch and the neighbors that block candidate probe positions. Selecting a surface patch during trajectory playback would highlight its supporting atoms and let the user follow them across frames. For example, as the Sec61 channel entrance narrows, the user could inspect which residues form the affected surface and identify neighboring atoms that block previously valid probe positions. A linked timeline could mark frames where a selected patch changes its supporting atoms or disappears. Users could return to a marked frame and compare the local atom arrangement before and after the change while keeping the camera fixed on the channel.

%-------------------------------------------------------------------------
\newpage
\section{Conclusion}

ISSES constructs the solvent-excluded surface needed to inspect a molecular trajectory from the current view. A van der Waals depth image bounds the first SES hit along each camera ray. The algorithm selects atoms whose geometric support can affect those hits and validates probes against their full local neighborhoods.

Across five datasets, ISSES builds the SES $1.55$--$6.28\times$ as fast as the fastest baseline per dataset and uses $71$--$93\%$ less peak construction GPU memory than SESDF. Construction costs grow slowly as hidden atoms are added in the fixed P22 view. All 901 consecutive YiiP hit masks match ground truth. These results show that ISSES supports interactive inspection of local SES changes in large assemblies.

%-------------------------------------------------------------------------
\vfill
\section*{Acknowledgments}
The research was supported by the King Abdullah University of Science and Technology (BAS/1/1680-01-01). We used OpenAI Codex to assist with code implementation and to polish the manuscript.

\clearpage
\bibliographystyle{eg-alpha-doi}
\begingroup
\let\originalbibliography\thebibliography
\renewcommand{\thebibliography}[1]{%
  \originalbibliography{#1}%
  \setlength{\itemsep}{1.25pt}%
}
\bibliography{eurovis2027_references}
\endgroup

\end{document}